\documentclass[11pt,a4paper]{article}
\usepackage[margin=2.5cm]{geometry}
\usepackage{amsmath,amssymb}
\usepackage{graphicx}\graphicspath{{figs/}}
\usepackage{booktabs}
\usepackage{xcolor}
\usepackage[colorlinks=true,linkcolor=blue!50!black,citecolor=blue!50!black,urlcolor=blue!50!black]{hyperref}
\newcommand{\Ds}{\Delta_\sigma}
\newcommand{\De}{\Delta_\varepsilon}
\newcommand{\zb}{\bar z}

\begin{document}
\title{The sparsest squid: an extremal principle that selects the Ising model in two and three dimensions}
\author{N.~Irges\\[4pt]
{\small\itshape Department of Physics, National Technical University of Athens,}\\
{\small\itshape Zografou Campus, GR-15780, Greece}\\
{\small\href{mailto:irges@mail.ntua.gr}{\nolinkurl{irges@mail.ntua.gr}}}}
\date{}
\maketitle
\begin{abstract}
We propose an extremal principle that selects the Ising model in the conformal bootstrap, and test it in $d=2$ and $d=3$. When the operator product expansion is applied to a correlator, a spectrum of operators, the degrees of freedom of the theory, is injected into it. The principle states that the correlator distributes these degrees of freedom in the volume available to it as sparsely as crossing symmetry and unitarity allow, which, in a thermodynamic analogy, corresponds to maximal entropy per degree of freedom. We view a correlator as a weighted graph, with the positions of the operators as its vertices and their scaling dimensions as weights. A convenient basis that defines such a graph is the squid basis: the distances that carry the scaling dimensions are the edges of the graph, while each conformal invariant corresponds to one and only one diagonal, a distance of the complete graph that is not an edge. In this basis the four-point function is the inverse squared area of a triangle, and the principle maximizes this area per unit central charge. In $d=2$ it selects the Ising model, and the selected correlator is the exact Ising correlator; in $d=3$ the maximum lies at the Ising point within the resolution of the computation (derivative order $19$).

\end{abstract}

\section{Introduction}\label{sec:idea}

The conformal bootstrap constrains conformal field theories (CFTs) by crossing symmetry and unitarity \cite{RRTV,ESP1,PRV}. Its extremal solutions often sit at physical theories: in three dimensions the Ising model appears at a kink of single-correlator bounds \cite{ESP1}, at the minimum of the lower bound on the central charge $C_T$ \cite{ESc}, and in the island of the mixed $\sigma$--$\varepsilon$ system \cite{KPS}. These are numerical facts; why a physical theory should be extremal is not understood \cite{EP}.

Consider a gas in a container of volume $V$. When two particles of the gas collide, a shower of new particles is produced. 
The number of particles ${\cal N}$ is then not fixed; it is produced by the system. In addition, creating a particle has a cost. 
Two familiar facts organize such a system. With nothing pushing back, the container expands as far as its walls allow. 
The entropy per particle of a dilute gas,
\begin{equation}
\frac S{\cal N}=\log\frac{V}{{\cal N}\lambda^{D}}+{\rm const},\qquad \frac\mu T=-\log\frac{V}{{\cal N}\lambda^{D}}+{\rm const},\label{eq:gas}
\end{equation}
with $\lambda\propto1/T$ the thermal wavelength and $D$ the dimension of the container, grows with the volume available to each particle: the more sparsely the particles are distributed, the more ways there are to arrange them. The second relation in \eqref{eq:gas} shows that
maximizing the entropy per particle is the same as making the chemical potential $\mu$ as negative as possible.
For a given number of particles at a given temperature, the free energy $F=-{\cal N}T\big(\log\frac{V}{{\cal N}\lambda^D}+1\big)$ is lowest 
in the container with the most volume per particle. Among all the containers its walls allow, the system therefore selects the one in 
which its particles are \emph{as sparse as possible}. From the point of view of information theory, $S$ is what one does not know about 
the microstate given the macrostate, and the maximal-entropy state is the one that encodes nothing beyond what the constraints force.
Next we will apply this picture to CFTs.

The squid representation \cite{IKT,IK} gives every crossing-symmetric conformal correlator a geometric form. 
This form in the language of graph theory is a squid graph. The configuration of the points at which the operators sit defines a \emph{shape}.
In particular, for a given shape of a 4-point squid, the corresponding correlator is proportional to the inverse squared area of a triangle, 
the \emph{base} of the squid; crossing and unitarity 
are the walls that decide which bases are allowed. The block expansion splits the inverse base area into positive \emph{legs}, one for each operator 
in the operator product $\sigma\times\sigma$. The legs are absent from the scalar squid itself 
(e.g.\ from $\langle\sigma\sigma\sigma\sigma\rangle$); they appear when two vertices of the squid merge, 
the analogue of a collision between particles of the gas. From the merged vertex sprouts the whole tower of operators, the stress tensor among them. 
Every leg costs area, since by unitarity each leg adds a positive amount to the inverse area: this is the cost of creating a particle mentioned above. 
The weight of the stress-tensor leg is fixed by the Ward identity to be proportional to $\Ds^2/C_T$, with $C_T$ the central charge. 
We will use $C_T$ as a measure of the degrees of freedom of the theory, analogous to ${\cal N}$ in the gas.

A heuristic dictionary is suggested by holography, where $C_T\propto R^{d-1}/G_N$ for an AdS radius $R$. 
The natural temperature of a space of radius $R$, de Sitter or the Hawking--Page temperature in AdS, is $T\propto1/R$, 
so the thermal wavelength is $\lambda\propto R$, and the number of degrees of freedom in Planck units is ${\cal N}\propto1/G_N$. 
The central charge is then the number of degrees of freedom times the thermal volume that each of them occupies, 
$C_T\propto {\cal N}\lambda^{d-1}$. With the volume of the container the squared area of the base, $V\propto A^2$ 
(in Section~\ref{sec:squid} this is the squid's own measure, the determinant of its squid matrix), the argument of the logarithm in \eqref{eq:gas} becomes
\begin{equation}
\eta\ \propto\ \frac{A^2}{C_T} ,\label{eq:idea}
\end{equation}
the squared area of the base per degree of freedom. Along an RG flow towards a conformal fixed point
the temperature is not constant and the system is not in equilibrium: 
$C_T$ runs with the scale, explicitly through a part proportional to the $\beta$-function \cite{IKa},
and implicitly through the couplings on which it depends.
At the fixed point the running stops; conformal invariance is a state of equilibrium, and the principle we define below compares such equilibria.
In words, our proposal is that the physical squid is the one that maximizes $\eta$ over all squids allowed by crossing and unitarity.
Specifically, the squid opens its base so that the degrees of freedom are distributed on it as sparsely as possible, 
which by \eqref{eq:gas} is maximal entropy per degree of freedom and minimal chemical potential. The precise definition 
of $\eta$ for the squid is Eq.~\eqref{eq:eta} in Section~\ref{sec:squid}. 

The $\eta$-principle combines two well-known extremal problems (Section~\ref{sec:squid}): (P1) the base wants to be as large as crossing 
and unitarity allow (maximal area, i.e.\ the lower bound on the correlator at the symmetric point \cite{PZ}), and (P2) the number of degrees of freedom as small as possible ($C_T$ minimization \cite{ESc}). 
It has been observed that the 3d Ising solution contains fewer operators than a generic solution to crossing, and conjectured that it minimizes $C_T$, making it in this sense the ``simplest'' CFT \cite{ESc}. Sparseness here means something different, a large base area per degree of freedom, and what we propose is that this single quantity is extremal.
Also, the thermodynamic picture is only a heuristic. It treats the degrees of freedom as a free gas, with crossing entering only through the allowed containers, 
and we do not claim that crossing leaves the free-gas form unchanged. The concrete tests below use only the definition of $\eta$ in Eq.~\eqref{eq:eta}.

We summarize our main results. We test the $\eta$-principle on the four-point function of the lightest $\mathbb Z_2$-odd scalar $\sigma$.
\begin{itemize}
\item \emph{$d=2$} (Section~\ref{sec:d2}). With the Virasoro vacuum block as the stress-tensor leg, the principle selects the 
Virasoro central charge $c=\frac12$ at $\Ds=\frac18$, and the squid it selects is the exact Ising correlator. The next four unitary minimal models ($p=4,\dots,7$) 
leave a corner in $\eta$ at their own central charge and at the dimension of $\phi_{1,2}$, where the level-two null-state curve crosses their central charge. 
The value of $\eta$ at these corners increases monotonically along the renormalization-group flows between them, and is largest at Ising. 
At six points the principle, now on the squared volume of a $4$-simplex, again selects Ising.
\item \emph{$d=3$} (Section~\ref{sec:d3}). With unitarity as the only input, the maximum of $\eta$ lies at the Ising point within 
the resolution of the computation, and in non-integer dimension it follows the Wilson--Fisher line. In the $\epsilon$-expansion, 
the Wilson--Fisher correlator reaches $\eta_*$ at second order.
\end{itemize}
Our numerical results have limited precision and are not meant to compete with precision bootstrap studies.
Our goal here is to introduce a principle that selects the physical theory in the simplest class, the correlator of a single real scalar;
a high-precision test will be the subject of a separate work.

\section{The squid and the extremal principle}\label{sec:squid}

In the squid representation \cite{IK} the conformal $N$-point function of scalar operators, $\Sigma_N \equiv \langle O_1\cdots O_N\rangle$, is
\begin{equation}
\Sigma_N=c_N\,\frac{R_N}{\det W_N},\qquad c_N=(-1)^{N-1}(N-1),\label{eq:squid}
\end{equation}
with $R_N$ a covariant prefactor that carries the weights (i.e. the scaling dimensions $\Delta_i$), and $W_N$ the \emph{squid matrix}, a symmetric $N\times N$ matrix 
with zero diagonal whose entries are the conformal invariants. 
Up to normalization, $1/\det W_N$ is the function of the invariants that conformal symmetry leaves undetermined.
In the original squid basis \cite{IKT} the invariants for $N=4$ were $u_{24}=\frac{x_{23}x_{14}}{x_{13}x_{24}}$ and $u_{34}=\frac{x_{23}x_{14}}{x_{12}x_{34}}$; 
here we use the more familiar $u=\big(u_{24}/u_{34}\big)^2$ and $v=u_{24}^2$. 
By convention the squid has its hub at the vertex $x_1$ and its body at $x_2$ and $x_3$, so that 
the edges $x_{12}$, $x_{13}$ and $x_{23}$ form a triangle; the tentacles are the edges $x_{14},\dots,x_{1N}$.
The remaining distances, which connect the body to the ends of the tentacles and those ends among themselves, are the \emph{diagonals}.
In $W_N$ the invariants are formed from coordinates $q_i$, which may, but need not, be
the $x_i$: in general the $q_i$ are points of an auxiliary space in which the invariants are constructed, and in this 
space the diagonals are called \emph{moduli}. We call the two moduli of $W_4$ $p$ and $q$.
The \emph{unit squid} \cite{IK} is the gauge in which every edge of the squid graph 
(hub, body and tentacles) carries the entry one; then the entries of the squid matrix are squared distances, $w_{ij}=|q_i-q_j|^2$, 
of the reference points $q_i$, and $\det W_N$ is a squared volume, Eq.~\eqref{eq:CM} below.

\begin{figure}[!htb]\centering
\includegraphics[width=0.55\textwidth]{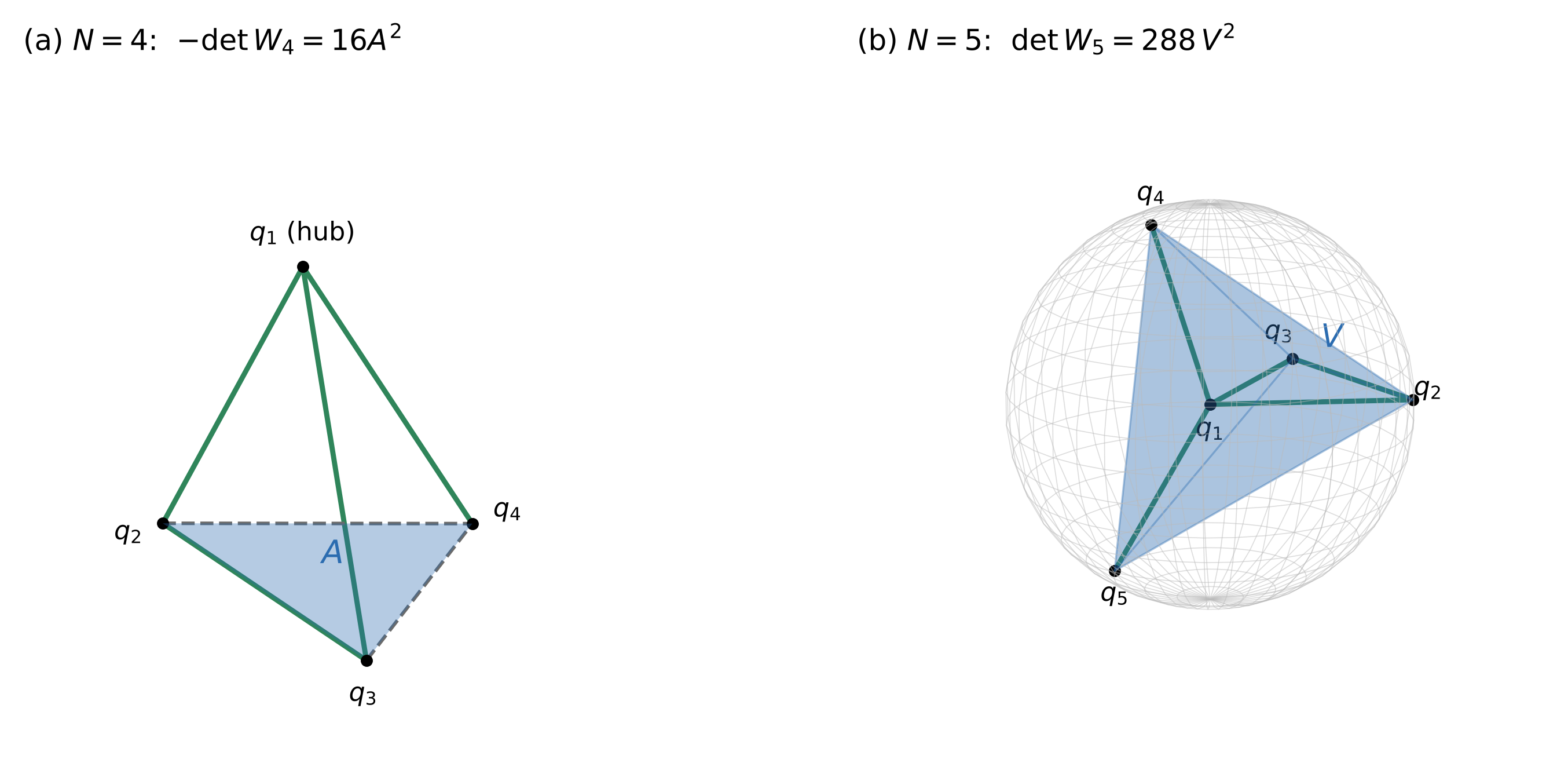}
\caption{What $\det W_N$ measures. In the unit squid the hub $q_1$ is at unit distance (green) from every 
other reference point, so $W_N$ is the Cayley--Menger matrix of the base and $|\det W_N|$ is, up to a constant, 
the squared volume of the base simplex, Eq.~\eqref{eq:CM}. (a) $N=4$, drawn for the 3d Ising correlator at 
$z=\frac12$ in the gauge of equal diagonals (dashed): the base is the triangle $q_2q_3q_4$ of area $A$. 
(b) $N=5$: the base is the tetrahedron $q_2q_3q_4q_5$ of volume $V$, here an illustrative one inscribed 
in the unit sphere about the hub ($|q_2q_3|=1$ is the body of the squid). For $N=6$ the base is a $4$-simplex.}\label{fig:detW}
\end{figure}

For four identical scalars, $\Sigma_4=(x_{12}x_{34})^{-2\Ds}g(u,v)$ with $u=z\zb$, $v=(1-z)(1-\zb)$, and the unit squid matrix 
and its determinant are
\begin{equation}
W_4=\begin{pmatrix}0&1&1&1\\1&0&1&p\\1&1&0&q\\1&p&q&0\end{pmatrix},\qquad
-\det W_4 = \frac{3}{g(v,u)} .\label{eq:W4}
\end{equation}
Crossing symmetry implies $g(v,u)=(v/u)^{\Ds} g(u,v)$.
The hub $q_1$ is at unit distance from $q_2,q_3,q_4$. The triangle $q_2q_3q_4$ is the \emph{base} of the squid, 
with sides $1$, $\sqrt p$, $\sqrt q$ (Fig.~\ref{fig:detW}a). Its area $A$ follows from Heron's formula \cite{IK},
\begin{equation}
\begin{gathered}16A^2=2(p+q)-1-(p-q)^2=-\det W_4 ,\\ \frac{A^2}{A^2_{\rm can}}=\frac1{g(v,u)} ,\end{gathered}\label{eq:area}
\end{equation}
where $A_{\rm can}=\sqrt3/4$ is the area of the \emph{canonical squid} (all entries of $W_4$ equal to 1, i.e.\ $g=1$: the identity leg alone).
The canonical squid has an equilateral triangle for base. Since every leg is positive at real $z$, $g(\frac12)>1$ and $A<A_{\rm can}$ for every allowed squid: 
the canonical base is the empty container.
At the \emph{symmetric shape} $z=\zb=\frac12$, where $u=v=\frac14$, crossing gives $g(v,u)=g(u,v)\equiv g(\frac12)$, and
$A^2/A^2_{\rm can}=1/g(\frac12)$ is the squared-area ratio that enters the definition of $\eta$. 
The correlator fixes the area of the base at every $z$, 
but not the shape of the base: $p$ and $q$ separately are a gauge choice.

Equation \eqref{eq:area} is the $N=4$ case of a general result \cite{IK}. 
In the unit squid the hub is at unit distance from every other reference point, so $W_N$ has the form 
$\begin{pmatrix}0&\mathbf 1^T\\ \mathbf 1&D\end{pmatrix}$, with $D$ the matrix of squared distances of the $N-1$ remaining points,
which contains the $\frac12N(N-3)$ moduli, as many as the independent cross ratios for $d\ge N-2$ (for smaller $d$ they obey Gram constraints). 
This is the Cayley--Menger matrix of those points: the hub plays the role of its border. Hence
\begin{equation}
\det W_N=(-1)^{N-1}\,2^{N-2}\big((N-2)!\big)^2\,V_{N-2}^2 ,\label{eq:CM}
\end{equation}
with $V_{N-2}$ the volume of the \emph{base}, the $(N-2)$-simplex spanned by all reference points 
except the hub (Fig.~\ref{fig:detW}). The correlator, $\Sigma_N\propto1/\det W_N$, is the inverse 
squared volume of the base at every configuration, and $|\det W_N|$ is the natural measure of the space 
that the squid's base offers. In particular $|\det W_4|=16A^2$, so the quantity of Eq.~\eqref{eq:idea} 
is $\eta\propto|\det W_4|/C_T$, its six-point version is $|\det W_6|/C_T$, etc.

Merging two vertices of the squid splits the normalized inverse squared area into legs,
\begin{equation}
g(u,v)=1+\sum_{O\in\sigma\times\sigma}p_O\,G_{\Delta_O,\ell_O}(u,v),\qquad p_O=\lambda^2_{\sigma\sigma O}\ge0 ,\label{eq:cb}
\end{equation}
one for each operator $O$ of dimension $\Delta_O$ and spin $\ell_O$, each positive by unitarity. 
The $\lambda_{\sigma\sigma O}$ are the OPE coefficients.

The squid feels the unitarity bound. The hub sees its tentacles through their two-point functions: 
for a hub at $y$ with tips $x_i$, $i=1,\dots,M$, on the unit sphere, consider
\begin{equation}
\begin{gathered}V(y)=\sum_{i=1}^M|y-x_i|^{-2\Ds},\\ \nabla_y^2|y-x|^{-s}=s(s+2-d)\,|y-x|^{-s-2},\quad s=2\Ds .\end{gathered}\label{eq:hub}
\end{equation}
For tips that form a spherical $2$-design (a regular simplex, a cross-polytope, \dots) the hub is a critical point of $V$ 
with Hessian $\frac{sM}{d}(s+2-d)\,\delta_{ab}$. The hub is therefore stable, a strict local minimum of $V$, 
if and only if $\Ds>\frac{d-2}2$; at $\Ds=\frac{d-2}2$, $V$ is harmonic and the critical point is degenerate, and below the bound the hub is a local maximum. 
This is the subharmonicity of $|x|^{-2\Ds}$, which is implied by the K\"all\'en--Lehmann positivity behind the 
scalar unitarity bound, since each massive propagator of the spectral representation is subharmonic away from its source. 
It is the one place where the hub geometry alone sees the spacetime dimension, and it places the free theory at the edge of the space of squids.

The stress-tensor leg is fixed by the Ward identity,
\begin{equation}
p_T=\kappa_d\,\frac{\Ds^2}{C_T},\qquad {\rm leg}_T(z)=p_T\,G_{d,2}(z) ,\label{eq:pT}
\end{equation}
where $G_{d,2}$ is the block of $T$ and the central charge $C_T$ is defined by the two-point function of the canonically normalized stress tensor \cite{OP},
\begin{equation}
\begin{gathered}
\langle T_{\mu\nu}(x)\,T_{\rho\sigma}(0)\rangle=\frac{C_T}{x^{2d}}\Big[\tfrac12\big(I_{\mu\rho}I_{\nu\sigma}+
I_{\mu\sigma}I_{\nu\rho}\big)-\tfrac1d\,\delta_{\mu\nu}\delta_{\rho\sigma}\Big],\\
I_{\mu\nu}(x)=\delta_{\mu\nu}-\frac{2x_\mu x_\nu}{x^2} ,
\end{gathered}\label{eq:CT}
\end{equation}
with $C_T^{\rm free}=d/\big((d-1)S_d^2\big)$, $S_d=2\pi^{d/2}/\Gamma(d/2)$, for one free real scalar 
($C_T^{\rm free}=3/(32\pi^2)$ in $d=3$). With blocks normalized as $G_{\Delta_O,\ell_O}\to r^{\Delta_O}\times$(normalized Gegenbauer polynomial) 
at small radial coordinate $r$, $\kappa_3=64\,C_T^{\rm free}$ (in $d=2$ we use instead the chiral blocks $k_{2h}(z)=z^h{}_2F_1(h,h;2h;z)$). In $d=2$ the stress tensor splits into 
$T(z)=-2\pi T_{zz}$ and $\bar T(\zb)$, and the Virasoro central charge $c$ is defined by
\begin{equation}
\langle T(z)\,T(0)\rangle=\frac{c/2}{z^4},\qquad c=2\pi^2C_T ;\label{eq:c}
\end{equation}
for each chiral half $p_T=2h^2/c$, $h=\Ds/2$, and the stress-tensor leg is the whole vacuum Virasoro block (see Section~\ref{sec:d2}).

At fixed $\Ds$ the allowed squids are the functions 
$g$ that are crossing symmetric, $g(u,v)=(u/v)^{\Ds}g(v,u)$, and have the expansion \eqref{eq:cb}. 
Two extremal problems on this set are standard, and $\eta$ below combines them:
\begin{itemize}
\item[(P1)] \emph{Maximal area}: the squid with the largest base at the symmetric shape, i.e.\ the largest $|\det W_4|$ (bounds of this kind on correlators in the Euclidean region are studied in \cite{PZ}),
\begin{equation}
\frac{A^2_{\max}}{A^2_{\rm can}}=\frac{|\det W_4|_{\max}}{3}=\frac1{m_0},\qquad m_0(\Ds)=\min_{\rm allowed}g(\tfrac12) ;\label{eq:P1}
\end{equation}
its minimizer is the \emph{maximal-area squid}.
\item[(P2)] \emph{The largest stress-tensor leg}: the squid with the largest $p_T$, i.e.\ the smallest $C_T$ 
allowed by crossing and unitarity ($C_T$ minimization \cite{ESc}). In $d=2$, it is the smallest central charge $c$.
\end{itemize}

At the symmetric shape $z=\frac12$ we define
\begin{equation}
\eta\equiv \frac{{\rm leg}_T(\frac12)}{\Ds^2\,g(\frac12)}=\frac{\kappa_d\,G_{d,2}(\frac12)}{C_T}\left(\frac{A}{A_{\rm can}}\right)^2  ,\label{eq:eta}
\end{equation}
the share of the inverse area carried by the stress tensor, per unit Ward charge $\Ds^2$. 
By \eqref{eq:pT} and \eqref{eq:area} it is the measure of the base per unit $C_T$, Eq.~\eqref{eq:idea}. 
At fixed $\Ds$ this is a linear-fractional program, which the substitution $p=y/t$, $t\,g(\frac12)=1$ 
turns into a linear program (Charnes--Cooper \cite{CC}) and which we solve directly, without bisection. 
The proposed principle is:
\begin{quote}
\emph{The physical squid is the one that maximizes $\eta$ over all squids allowed by crossing and unitarity.}
\end{quote}
In practice we first maximize at fixed $\Ds$,
\begin{equation}
\eta_*(\Ds)=\max_{\rm allowed}\eta ,\label{eq:etastar}
\end{equation}
and then locate the maximum of $\eta_*$ over $\Ds$ (in $d=2$ also over $c$). The principle thus makes two statements: the selected theory sits at the maximum of $\eta_*(\Ds)$, and its correlator is the squid that attains $\eta_*$ at its own $\Ds$. Other theories described by the same squid need not be maxima (Section~\ref{sec:disc}).
The quantity $\eta$ contains both known extremal problems: at fixed $C_T$ maximizing it is (P1), at fixed area it is (P2). 
In every case below the maximizer of $\eta$ at fixed $\Ds$ is the maximal-area squid itself (in $d=3$ to within the solver tolerance, $10^{-5}$ in $g(\frac12)$), 
so $\eta_*$ is the inverse $C_T$ of the maximal-area squid times its squared area.

\section{Two dimensions}\label{sec:d2}

In $d=2$ the Ising data are known exactly ($\Ds=\frac18$, $\De=1$, $c=\frac12$), which makes the test clean.

With global blocks only, the largest $p_T$ is unbounded in $d=2$ because twist-zero operators of every spin are allowed, so $\eta$ cannot be maximized. 
In two dimensions the stress tensor $T$ generates the Virasoro algebra, and its leg is the vacuum Virasoro block:
\begin{equation}
\begin{gathered}
g(z,\zb)=\big|z^{2h}\mathcal F_c(0;z)\big|^2+\sum_{O\ne\mathbb{I}}p_O\,G_O(z,\zb),\\
\eta=\frac{|2^{-2h}\mathcal F_c(0;\frac12)|^2-1}{\Ds^2\,g(\frac12)} ,
\end{gathered}\label{eq:vir}
\end{equation}
with $\mathcal F_c(0;z)$ from Zamolodchikov's elliptic recursion \cite{Zam,Perlmutter} and global blocks for all other operators, 
with no further conserved currents. The numerator of $\eta$ depends only on $(c,\Ds)$. Besides $T$ and $\bar T$ it contains the composites $T\bar T$, $(TT)-\frac3{10}\partial^2T,\dots$, which add about $1\%$ at the Ising point, so that in $d=2$, $\eta\propto A^2/c$ up to these terms. At fixed $c$, maximizing $\eta$ 
is nothing but the maximal-area problem, and $\eta_*(\Ds)$ is its maximum over $c$.

\begin{figure}[!htb]\centering
\includegraphics[width=\textwidth]{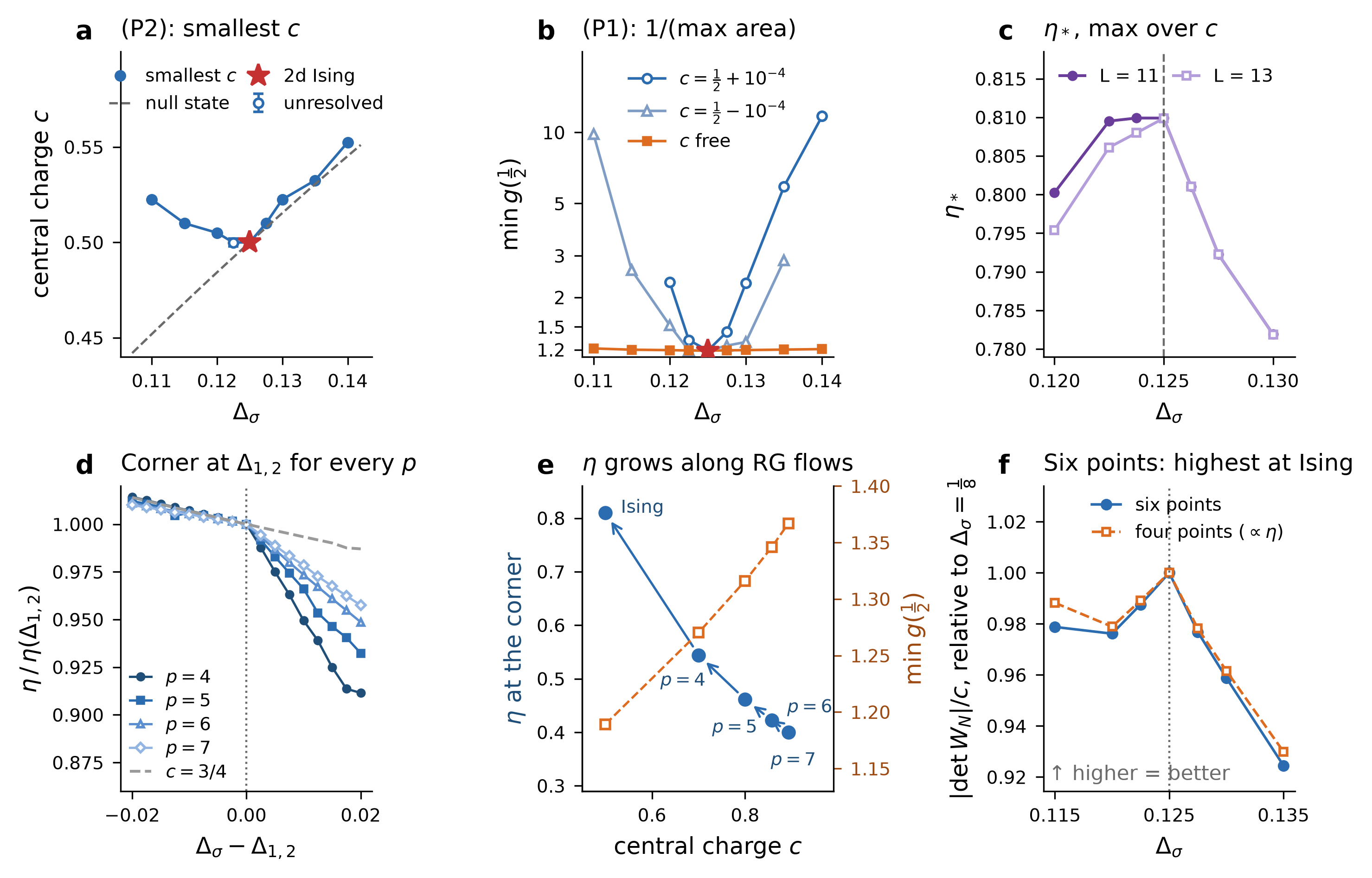}
\caption{$d=2$, with the Virasoro vacuum block as the stress-tensor leg. (a) (P2): the smallest central charge that admits a solution 
(non-identity scalars at $\Delta\ge0.5$); open symbols: within $0.002$ of $c=\frac12$, where the programs alternate between solutions 
and numerical failures (bars: resolution); dashed: the level-two null-state relation $c(h)=2h(5-8h)/(2h+1)$; star: 2d Ising. 
(b) (P1): inverse maximal squared area at $c=\frac12\pm10^{-4}$ and with $c$ free; missing points: solver failures; star: 
exact 2d Ising. (c) $\eta_*(\Ds)$, Eq.~\eqref{eq:etastar}, maximized also over $c$, at two derivative orders. (d) The unitary minimal models $p=4,\dots,7$: $\eta$ at $c=c_p+10^{-4}$, divided by its value at $\Delta_{1,2}$, against $\Ds-\Delta_{1,2}$; dashed: the control $c=\frac34$, centred at $\Ds=0.2$, off its null-state point $\Ds\simeq0.2235$. (e) $\eta$ (circles, left axis) and the smallest $g(\frac12)$ (squares, right axis) at the corner $(c_p,\Delta_{1,2})$, $p=3,\dots,7$ (Ising, tricritical and tetracritical Ising, $\mathcal M(7,6)$, $\mathcal M(8,7)$); $p=3$ is the exact Ising correlator; arrows: the RG flows $\mathcal M(p+1,p)\to\mathcal M(p,p-1)$. (f) Six points: the largest $|\det W_6|/c\propto1/(c\,f_6)$, with $f_6$ the lower bound on the hexagon six-point function from comb-channel positivity and the four-point squid inherited at $(\Ds,c)$, maximized over $c\in\{c_{\min},c_{\min}+0.02,c_{\min}+0.05\}$, and its four-point counterpart $|\det W_4|/c\propto1/(c\,\min g(\frac12))\propto\eta$, both relative to their value at $\Ds=\frac18$; the order of the two leftmost points reflects the resolution of $c_{\min}$ near $\frac12$. Dashed or dotted vertical lines: $\Ds=\frac18$ and $\Delta_{1,2}$.}\label{fig:d2}
\end{figure}

(P2) alone, i.e.\ the smallest central charge that admits a solution (with non-identity scalars at $\Delta\ge0.5$), reaches $c=\frac12$ but does so over 
a band of $\Ds$ just below $\frac18$ and, at the order used here, cannot single out a point inside it (Fig.~\ref{fig:d2}a). Close to $c=\frac12$ the vacuum 
block has a pole, and the linear programs alternate between solutions and numerical failures as $c$ varies. There the smallest $c$ 
is resolved only to the width of the bars in the figure, and a value slightly below $\frac12$ inside this band is not evidence for 
$c<\frac12$. (P1) at $c=\frac12$ resolves the band: as a function of $\Ds$ the maximal area peaks at 
$\frac18$, sharply on the side $c=\frac12+10^{-4}$ of the pole (Fig.~\ref{fig:d2}b), and there the maximal-area squid is the exact Ising correlator, $g(\frac12)=2^{1/4}$, to six digits. 
The squid that maximizes $\eta$ at the Ising point is the Ising correlator itself. Maximized over $c$, $\eta_*$ is largest 
at $c=\frac12$ and has a flat maximum that includes $\Ds=\frac18$ (Fig.~\ref{fig:d2}c), whose width is set by the pole of the 
vacuum block, a level-$6$ null state of the vacuum module whose residue vanishes at the Ising weights $h=0,\frac1{16},\frac12$ but not at neighbouring $h$.

The unitary minimal models $\mathcal M(p+1,p)$ have $c_p=1-6/(p(p+1))$ and their degenerate operator $\phi_{1,2}$ has 
$\Delta_p=(p-2)/(2(p+1))$. For $p=3$, the Ising model, $\phi_{1,2}=\sigma$. For $p\ge4$ the four-point function of $\phi_{1,2}$ 
is a squid of the same type, since $\phi_{1,2}\times\phi_{1,2}={\bf 1}+\phi_{1,3}$, although $\phi_{1,2}$ is no longer the 
spin field (in tricritical Ising it is the $\mathbb Z_2$-even energy operator). Holding $c$ at $c_p$ for $p=4,\dots,7$ (tricritical and tetracritical Ising, $\mathcal M(7,6)$ and $\mathcal M(8,7)$; the three-state Potts model at $c=\frac45$ does not contain $\phi_{1,2}$), $\eta$ has a sharp corner at $\Delta_p$, where its slope grows by a factor $4$--$7$ (Fig.~\ref{fig:d2}d). The corner is set by the null state rather than by the minimal model: it lies on the level-two null-state curve of Fig.~\ref{fig:d2}a, and at a non-minimal $c$ it appears at the corresponding $\Ds$ (for $c=\frac34$ at $\Ds\simeq0.2235$; the control window of Fig.~\ref{fig:d2}d, centred at $0.2$, shows none), since the linear programs do not impose full Virasoro unitarity \cite{FQS}. At $c=c_p$ the curve passes through $\Delta_{1,2}$, so each minimal model is marked by the squid at its own central charge, and at $p=3$ the corner becomes the maximum of $\eta_*$. The value of $\eta$ at the corners increases along every flow $\mathcal M(p+1,p)\to\mathcal M(p,p-1)$ \cite{ZamFlow}, from $0.400$ at $p=7$ to $0.810$ at Ising (Fig.~\ref{fig:d2}e). Part of this is the $c$-theorem, since $\eta\propto A^2/c$, but the area grows along the flows as well.

By Eq.~\eqref{eq:CM} the principle has a six-point version: the six-point squid should maximize the squared volume 
of its base, a $4$-simplex, per unit central charge, $|\det W_6|/c$. In $d=2$ this can be tested with genuine six-point positivity. 
In the comb channel of $\langle\sigma\sigma\sigma\sigma\sigma\sigma\rangle$, with $O_1,O_3\in\sigma\times\sigma$ and 
$O_2\in O_1\times\sigma$, the products $\lambda_{\sigma\sigma O_1}\lambda_{O_1\sigma O_2}\lambda_{O_2\sigma O_3}\lambda_{O_3\sigma\sigma}$ 
form a positive semidefinite matrix in $(O_1,O_3)$ for every $O_2$, and the row $O_1={\bf 1}$ is the four-point squid. 
For each $(\Ds,c)$ we fix this row to the four-point maximal-area squid with the Virasoro vacuum block and compute the smallest 
value $f_6$ of the six-point function at the regular hexagon allowed by crossing and comb-channel positivity, i.e. $f_6\propto1/|\det W_6|$. 
At the Ising point $f_6$ agrees with the exact Ising value $(3/2)^{3/4}$ to $0.02\%$. At every $\Ds$ the best squid is the one at the 
smallest allowed $c$, and across $\Ds$ the six-point principle selects Ising (Fig.~\ref{fig:d2}f). The six-point volume alone also 
peaks at Ising, and more sharply than the four-point area. Thus the principle holds at six points as well, and there it selects Ising slightly more sharply.

In $d=2$ the two ingredients of $\eta$, the area (P1) and the central charge (P2), act on different parts of $\det W_4$. 
Take a correlator with two holomorphic channels, the vacuum and $\varepsilon$, and write its $s$-channel decomposition as 
$g(u,v)=|f_1|^2(1+|w|^2)$, where $f_1=z^{2h}\mathcal F_c(0;z)$, with $h=\Ds/2$, is the vacuum block normalized to $f_1(0)=1$ 
and $w$ is the ratio of the $\varepsilon$ block to it. The squid matrix sees the crossed function: by \eqref{eq:W4} $-\det W_4=3/g(v,u)$, 
and crossing, $g(v,u)=(v/u)^{\Ds}g(u,v)$ with $v/u=|(1-z)/z|^2$, gives
\begin{equation}
\begin{gathered}
-\log\frac{-\det W_4}{3}=\log|F_1|^2+\log\big(1+|w|^2\big),\\ F_1=f_1\Big(\frac{1-z}{z}\Big)^{\Ds} .
\end{gathered}\label{eq:split}
\end{equation}
The factor $((1-z)/z)^{\Ds}$ in $F_1$ is thus the crossing factor, and $F_1$ is holomorphic. 
The two terms play different roles. The first carries $c$, through the vacuum block. Being the squared modulus of a holomorphic function, 
it is harmonic away from $z=0,1$ and drops out of the metric $\partial\bar\partial\log g(v,u)=-\partial\bar\partial\log|\det W_4|$ on the space of shapes. 
The second term is a Fubini--Study potential, and it determines the metric. 
The area, unlike the metric, involves both terms, so $c$ enters $\eta$ through $A$ as well as through the explicit $1/c$.
When $g$ has exactly two holomorphic channels, 
as the level-two null state of $\sigma$ guarantees \cite{BPZ}, the metric has constant curvature $4$. With more channels its curvature 
is at most $4$. 
The curvature also counts channels: for $g=\sum_{i=1}^{n}p_i|F_i|^2$ with all $p_i>0$, as for a diagonal correlator 
with $n$ holomorphic channels, the metric is induced from $\mathbb{CP}^{n-1}$ and has curvature $K\le4$, with $K\equiv4$ only 
when the curve lies in a line, i.e.\ $n=2$. The level-two null state therefore gives the squid the fewest channels, the equality case of this bound.

\section{Three dimensions}\label{sec:d3}

\begin{figure}[!htb]\centering
\includegraphics[width=\textwidth]{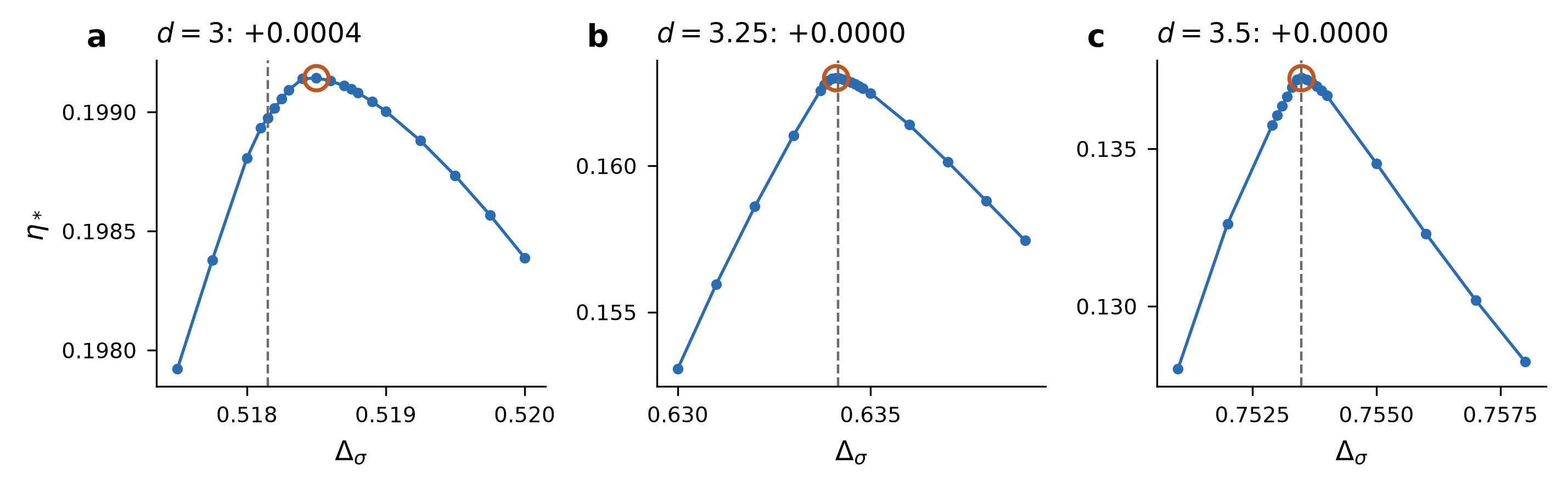}
\caption{$\eta_*(\Ds)$, Eq.~\eqref{eq:etastar}, at derivative order $19$, unitarity only, with the same spectrum in 
(a) $d=3$, (b) $d=3.25$, (c) $d=3.5$. Dashed: Ising/Wilson--Fisher (WF) $\Ds$. 
Ring: the largest $\eta_*$ on the grid; the panel titles give its distance from the dashed line.}\label{fig:fracd}
\end{figure}

In $d=3$ we use unitarity only, with all operators above their unitarity bounds, with $T$ as a separate operator.
At each $\Ds$ the maximizer of $\eta$ is the maximal-area squid, which has a corner just below the Ising point, 
where a spurious $\mathbb Z_2$-even scalar $S$, absent in 3d Ising, decouples \cite{ESc,CMO}. $S$ is a concrete example 
of the principle of Section~\ref{sec:idea}: it is one more leg sprouting from the merged vertex adding one more degree of freedom on the base.
The extra state costs area. Forcing some of it into the squid at the Ising point lowers the maximal area by about an order of magnitude more 
than its own leg. Crossing makes the other legs readjust, and the readjustment amplifies the cost instead of absorbing it. 
In the language of Eq.~\eqref{eq:gas}, sprouting $S$ raises the chemical potential, and the squid that maximizes $\eta$ is the 
one in which $S$ has decoupled. Past the corner its leading scalar is $\varepsilon$, close to the 3d Ising value (the spectrum on both 
sides of the corner is listed in Table~\ref{tab:spec}). Along these squids $\eta_*$ rises, reaches a maximum and falls again.
The maximum lies just above 3d Ising (Fig.~\ref{fig:fracd}a).

The location of the maximum does not change when the spectrum grid is shifted, when the Ward charge 
$\Ds^2$ in Eq.~\eqref{eq:eta} is replaced by a nearby power, or when $A^2$ is replaced by another power of the area. Along the 
maximal-area squids the area varies slowly, and the location of the maximum is set by $C_T$. The area selects the maximal-area squids
(the container) and on that branch the theory with the fewest degrees of freedom is selected. We have checked that the selected squid also does not depend on the shape 
at which its base is measured. On the $S$-free side of the corner the maximal-area squid has the maximal area at every shape we tested, 
while below the corner, where $S$ is present, different shapes are won by different squids, and forcing $S$ into the squid destroys 
this shape independence.
At lower derivative order the maximum of $\eta_*$ lies further above the Ising point.

Repeating the computation in $d=3.25$ and $3.5$, $\eta_*$ again has a maximum, close to the Wilson--Fisher value of $\Ds$ \cite{ESfrac,CMO} (Fig.~\ref{fig:fracd}b,c). 
In all three dimensions $\eta_*$ rises steeply below the maximum and falls slowly above it, and the maximum sits $0.0004$ above the Ising value in $d=3$ and at the Wilson--Fisher value, to within the grid step $0.0001$, in $d=3.25$ and $3.5$.

\begin{figure}[!htb]\centering
\includegraphics[width=0.6\textwidth]{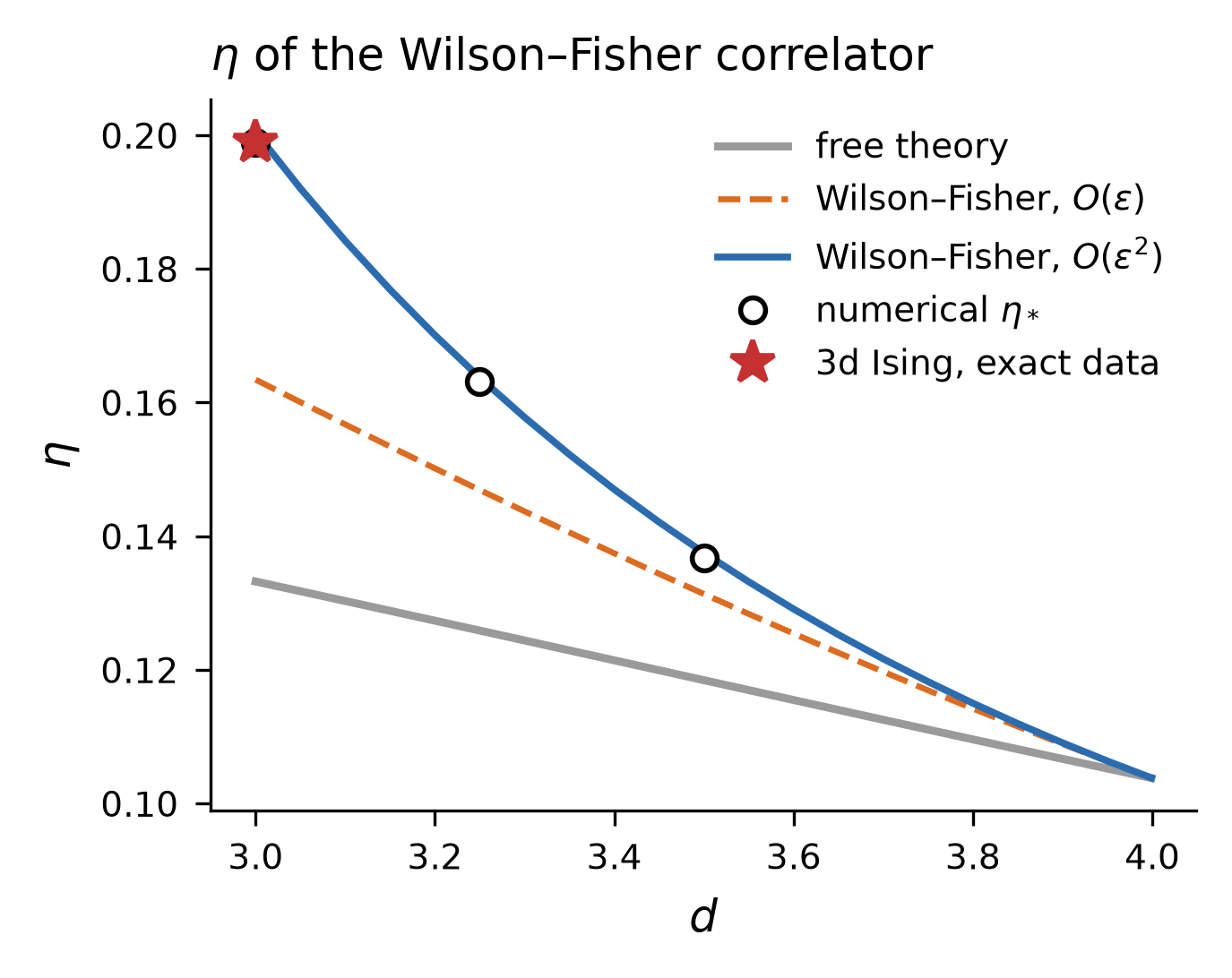}
\caption{$\eta$ of the Wilson--Fisher correlator in $d=4-\epsilon$ at $O(\epsilon)$ (dashed) and $O(\epsilon^2)$ (solid), 
from the correlator of \cite{BDH} and $C_T$ of \cite{AHvL}; grey: free theory; circles: numerical $\eta_*$ at the 
Wilson--Fisher $\Ds$, at derivative order $19$; star: the exact 3d Ising values of $g(\frac12)$ and $C_T$.}\label{fig:eps}
\end{figure}

The principle requires the physical correlator to be the squid that maximizes $\eta$ 
at its own $\Ds$. Near four dimensions this can be tested analytically, independently of the numerics. The Wilson--Fisher correlator 
is known in closed form to $O(\epsilon^2)$ \cite{BDH}. In the normalization $\Sigma_4=F(u,v)/(x_{13}x_{24})^{2\Ds}$, 
$F=1+u^{-\Ds}+v^{-\Ds}+\epsilon F^{(1)}+\epsilon^2F^{(2)}+O(\epsilon^3)$, with $\Ds=1-\frac\epsilon2+\frac{\epsilon^2}{108}$, 
and $C_T/C_T^{\rm free}=1-\frac{5}{324}\epsilon^2+O(\epsilon^3)$ \cite{Petkou,AHvL,IKa}. The four-loop $C_T$ of \cite{IKa}, 
evaluated at the fixed point, also reproduces the $O(\epsilon^3)$ coefficient of \cite{AHvL}. At the symmetric shape $g=u^{\Ds}F$ gives
\begin{equation}
\begin{gathered}
g_{\rm WF}(\tfrac12)=2+4^{-\Ds}+\tfrac14\Big[\epsilon F^{(1)}(\tfrac12)\\+\epsilon^2\big(F^{(2)}(\tfrac12)
+\log2\,F^{(1)}(\tfrac12)\big)\Big]+O(\epsilon^3),\\ F^{(1)}(\tfrac12)=-\tfrac83\log2 ,\quad F^{(2)}(\tfrac12)\simeq-0.0961 ,
\end{gathered}\label{eq:gWF}
\end{equation}
where $F^{(2)}(\tfrac12)$ is obtained by evaluating the closed-form $O(\epsilon^2)$ correlator of \cite{BDH} numerically 
at $z=\zb=\tfrac12$. Then $\eta_{\rm WF}=\kappa_dG_{d,2}(\frac12)/(C_T\,g_{\rm WF}(\frac12))$. Figure~\ref{fig:eps} compares 
it with the numerical $\eta_*$ at the Wilson--Fisher $\Ds$. At $O(\epsilon)$ the Wilson--Fisher correlator falls well short of 
$\eta_*$ while at $O(\epsilon^2)$ it reaches it in every dimension, to about the accuracy of the series and of the numerics.
In $d=3$ the numerical $\eta_*$ at the Ising $\Ds$, $0.19898$, agrees to $0.01\%$ with the value $0.19895$ obtained from the 3d Ising 
$g(\frac12)=1.76855$ and $C_T/C_T^{\rm free}=0.946539$ \cite{CDEKMPS} (star); we evaluate $g(\frac12)$ from the conformal block expansion with the $\mathbb Z_2$-even operators below $\Delta=9$ of \cite{CDEKMPS}, approximating the rest by the generalized free field, which contributes $3\times10^{-6}$. The same expansion reproduces the value $0.6827$ of the correlator relative to its Gaussian value at $z=e^{i\pi/3}$ quoted in \cite{CDEKMPS}.
Since the truncated problem relaxes crossing, $\eta_*$ is an upper bound on $\eta$ 
for every consistent squid, so the agreement brackets the maximum. The Wilson--Fisher correlator thus approaches, 
as the order increases, the squid that maximizes $\eta$. The expansion also shows why the interacting theory is preferred 
to the free one. At $O(\epsilon)$ the interaction enlarges the base ($g(\frac12)$ decreases by $\frac23\log2\,\epsilon$ relative to the free theory in the same dimension), 
while $C_T$ changes only at $O(\epsilon^2)$. What perturbation theory cannot provide is the location of the maximum 
of $\eta_*(\Ds)$, which needs squids away from the fixed point.

The free scalar sits at the unitarity bound, $\Ds=\frac{d-2}2$, at the edge of the space of squids (Section~\ref{sec:squid}). 
In $d=3$ it is a competitor of the Ising model, and the principle disfavours it: its value of $\eta$ is well below the Ising value 
(Fig.~\ref{fig:eps}, grey), because the interaction enlarges the base while $C_T$ changes only at second order. 
In $d=4$ the situation is different, since there the Wilson--Fisher fixed point \emph{is} the free theory, at $\Ds=1$. 
A consistent principle should therefore do two things in $d=4$: at $\Ds=1$ the free correlator should be the squid that maximizes 
$\eta$, and the maximum of $\eta_*(\Ds)$ should lie at $\Ds=1$. Both hold numerically. As $\Ds\to1$ the squid of largest $\eta$ becomes the free correlator: at $\Ds=1+10^{-5}$ and order $15$ its legs sit 
at $\phi^2$, $T$ and the higher-spin currents, and $\eta_*=0.103785$, against $0.103781$ for the free theory. The maximum of $\eta_*(\Ds)$ moves to 
$\Ds=1$ as the order increases: it lies at $\Ds=1.0001$ at order $13$ and within $5\times10^{-6}$ of $1$ at order $15$, and at orders $17$ and $21$ $\eta_*$ 
still rises at the closest point computed, $\Ds=1+10^{-6}$. The programs do not converge closer to $\Ds=1$, so the last statement is a trend at the 
highest orders reached, not a value computed at $\Ds=1$.

\section{Conclusions}\label{sec:disc}

One extremal principle on the squid, the largest squared base area per degree of freedom, Eq.~\eqref{eq:eta}, selects the Ising model in 
$d=2$, where the selected squid is the exact Ising correlator, and, within the resolution of the computation, in $d=3$; it follows the Wilson--Fisher line in non-integer dimension, 
and in $d=2$ it holds also at six points, on the squared volume $|\det W_6|$ of a $4$-simplex. In the $\epsilon$-expansion the 
Wilson--Fisher correlator approaches the squid that maximizes $\eta$ as the order increases, an analytic check independent of the numerics. 
In $d=2$, $\eta$ at the minimal-model corners increases along the RG flows between them (Fig.~\ref{fig:d2}e), which suggests reading the principle as an $\eta$-theorem whose endpoint is Ising; 
in $d=3$ the free scalar, the UV end of the flow to Ising, likewise has smaller $\eta$. The free scalar in $d=3$ is disfavoured; in $d=4$, where the Ising point is the free theory, the maximum of $\eta_*$ moves to the free correlator as the derivative order increases.

The two ingredients of $\eta$ are known separately. Maximal-area squids are extremal 
solutions of the single-correlator problem and $C_T$ minimization is the c-minimization of \cite{ESc}, whose extremal spectrum 
coincides near Ising with that of the kink. The question is therefore what the combination adds. The answer differs between the two dimensions:
\begin{itemize}
\item In $d=3$ the location of the maximum is set by $C_T$. The area selects the branch, the maximal-area squids
and on it the squid with the fewest degrees of freedom is selected by $\eta$. This is not the standard c-minimization, which minimizes the lower 
bound on $C_T$ over all allowed squids and is realized by a different, degenerate squid. Here $\eta$ uses the $C_T$ of the maximal-area squid itself. 
A direct test shows that in $d=3$ the area has no independent selecting power by itself. 
Holding $C_T$ fixed and maximizing the area, the largest area is reached 
just before the fixed value leaves the allowed region, so its position follows the value of $C_T$ that is imposed 
(it moves to larger $\Ds$ as the imposed $C_T/C_T^{\rm free}$ is raised from $0.9465$ to $0.960$).
\item In $d=2$ the roles are reversed: the area decides, and at high order even with $c$ free. At fixed $c$ the numerator of $\eta$ is fixed and maximizing $\eta$ is maximizing area. 
C-minimization alone gives a band that it cannot resolve. At $c=\frac12$ the area resolves it sharply (Fig.~\ref{fig:d2}b). 
The corners at the other minimal models are likewise produced by the area at fixed $c$ and at six points the base volume selects 
Ising even more sharply than the four-point area. (Full Virasoro unitarity, which the linear programs do not impose, would by itself 
exclude non-minimal $c<1$ \cite{FQS}.)
\end{itemize}
The message from the analysis is that neither ingredient alone selects Ising in both dimensions. In $d=2$ maximal area alone peaks slightly below Ising at the derivative order used here, but the peak moves to $\Ds=\frac18$ as the order increases (we checked this with global blocks up to order $19$); in $d=3$ it has a corner, not a maximum. $C_T$ minimization alone gives a band in $d=2$. The content of the $\eta$-principle is that one quantity, 
the squared volume of the squid's base per degree of freedom, does so in both, with the area deciding in $d=2$ and $C_T$ 
in $d=3$. We do not claim however that it locates Ising more precisely than the established methods.

\begin{table}[!t]\centering\footnotesize\setlength{\tabcolsep}{4pt}
\begin{tabular}{llllll}
\toprule
operator & field theory & below ($\Ds=0.512$) & above ($\Ds=0.520$) & 3d Ising \cite{CDEKMPS} & share of $g(\frac12)-1$\\
\midrule
$\varepsilon$ & $\phi^2$ & $\Delta=1.328$ & $\Delta=1.430$ & $1.412625$ & $88\%\to87\%$\\
$S$ (spurious) & none in Ising & $\Delta=2.70$ & absent & -- & $0.45\%\to0$\\
$\varepsilon'$ & $\phi^4$ & $\Delta=4.05$ & $\Delta=4.07$ & $3.82961$ & $0.03\%\to0.06\%$\\
$T_{\mu\nu}$ & $\phi\,\partial_\mu\partial_\nu\phi$ & $\Delta=3$ & $\Delta=3$ & $3$ & $11\%\to13\%$\\
second spin $2$ & -- & $\Delta\approx5.81$ & $\Delta\approx5.05$ & $5.50934$ & $\sim0.01\%$\\
spin $4$ & $\phi\,\partial^4\phi$ & $\Delta=5.01$ & $\Delta=5.03$ & $5.022622$ & $0.3\%\to0.4\%$\\
spin $6$ & $\phi\,\partial^6\phi$ & $\Delta\approx7.03$ & $\Delta=7.04$ & $7.028460$ & $0.01\%$\\
\bottomrule
\end{tabular}
\caption{The spectrum of the maximal-area squid in $d=3$ on both sides of the corner, at derivative order $L=11$, unitarity only. 
Last column: the share of each leg in $g(\frac12)-1$, below $\to$ above the corner.}\label{tab:spec}
\end{table}

The principle is formulated on one correlator, the four-point function of identical scalars. 
In $d=2$ each unitary minimal model that we tested ($p\le7$) leaves a mark on this squid through its operator $\phi_{1,2}$, a corner of $\eta$ at its own 
$c$ and $\Delta_{1,2}$ (the corner follows the level-two null-state curve and appears at non-minimal $c$ as well), 
but only Ising is the maximum. A principle on squids therefore comes with a class of squids
and selects the extremal member of the class; other theories need other squids. 

In $d=3$ the maximum is shallow and drifts towards the Ising point as the derivative order increases; in $d=4$ its approach to the free theory 
is a trend up to order $21$. The amplified cost of the spurious scalar $S$ 
(Section~\ref{sec:d3}) suggests that the legs also act on each other, as in the excluded volume of a real gas, 
and $\eta$ would then be the ideal-gas limit of a more general quantity. 
We can state the range of validity as follows. The index $\eta$ has been tested on the four-point function of a single real scalar in $2\le d\le4$. 
In $3\le d\le3.5$ the maximal area rises steeply up to the physical theory and slowly above it, and $\eta$ has its maximum near this corner because $C_T$ grows faster than the area above it; in $d=2$ the selection comes instead from the null-state corner at fixed $c$, and in $d=4$ the free theory sits at the unitarity bound. 
For the $O(N)$ models in $d=3$, with the same index built on the $O(N)$ system and $\Ds$ scanned up to $2$, the corner of the area remains, but above it $C_T$ grows more slowly as $N$ increases: for $N=2$ the maximum of $\eta$ near the model is only a local one, for $N=3$ it is displaced, and for $N\ge4$ there is none near the model. 
For several fields $C_T$ has to be replaced by another measure of the number of degrees of freedom, which will be discussed elsewhere. 

\appendix

\section{Numerical methods}\label{app:num}
\paragraph{The linear programs} At fixed $\Ds$, crossing for $\langle\sigma\sigma\sigma\sigma\rangle$ is expanded in derivatives 
around the symmetric point $z=\zb=\frac12$ up to a total order $L$, which turns it into a finite set of linear equations $A\,p=b$ 
for the leg weights $p_O\ge0$ of a discretized spectrum. Maximizing $\eta=p_T\,G_T(\frac12)/\big(\Ds^2\,g(\frac12)\big)$, 
with $g(\frac12)=1+\sum_Op_O\,G_O(\frac12)$, is a linear-fractional program. With $t=1/g(\frac12)$ and $y=t\,p$ (Charnes--Cooper) 
it becomes the linear program: maximize $y_T\,G_T(\frac12)$ subject to $A\,y-t\,b=0$, $t+\sum_Oy_O\,G_O(\frac12)=1$, $y\ge0$, 
$t\ge0$. The maximal-area problem (P1) is the same program with the objective replaced by the minimization of $g(\frac12)$. 
In $d=2$ the linear programs are solved with HiGHS \cite{HiGHS} on crossing equations computed in $30$-digit arithmetic, and each value is confirmed by a dual 
bound evaluated in the same arithmetic. For $d\ge3$ we use a simplex in $113$-bit arithmetic with column generation over a continuous spectrum, 
with blocks tabulated in $113$-bit arithmetic.

\paragraph{$d=3$, non-integer $d$ and $d=4$} We use $L=19$, and $L=13$ for comparison. The blocks are computed with the radial 
recursion and include spins up to $36$ and dimensions up to $28$ (spins and dimensions up to $30$ give the same values). The stress tensor is a separate column 
at $(\Delta,\ell)=(d,2)$, and all other operators lie at or above their unitarity bounds. The grids in 
$\Ds$ have steps $0.00025$ in $d=3$ and $0.001$ in $d=3.25$ and $3.5$, refined to $0.0001$ near each maximum. In $d=4$ we use $L=13$ to $21$. In the fixed-$C_T$ test, $p_T=64\,\Ds^2\,C_T^{\rm free}/C_T$ is held fixed at 
$C_T/C_T^{\rm free}=0.9465$, $0.950$ and $0.960$, and $g(\frac12)$ is minimized; this test is in double precision on a spectrum grid of step $0.01$ and fixes the direction of the shift, not its size. Shape independence was tested at $L=11$ and 
$13$ at $z=0.1$, $0.2$, $0.3$, $0.45$, $\frac{1+i}2$ and $e^{i\pi/3}$, with an exact-arithmetic simplex.

\paragraph{Spectrum across the corner} The operators of the maximal-area squid are read off the solution of the linear program, 
with neighbouring grid points of the same spin merged. Table~\ref{tab:spec} lists them on both sides of the corner in $d=3$, at $L=11$, where the corner lies at $\Ds=0.5155$. Below the corner the squid contains the spurious scalar $S$; 
its dimension climbs and its share falls to zero at the corner, and above the corner the next scalar is $\varepsilon'$. 
Above the corner the operator content is that of 3d Ising within the precision of this order, and $T$ sits exactly at $\Delta=3$. 
The same decoupling occurs at every $d$ between $2.5$ and $3.5$ that we examined.

\paragraph{$d=2$, four points} The four-point computations use $L=11$; the profile $\eta_*(\Ds)$ of Fig.~\ref{fig:d2}c is also shown 
at $L=13$. The stress-tensor leg is the vacuum Virasoro block $\mathcal F_c(0;z)$, computed with Zamolodchikov's elliptic recursion \cite{Zam,Perlmutter} 
with poles up to level $20$ in $30$-digit arithmetic. Its residues agree with a Gram-matrix computation up to level $9$, and at 
$c=\frac12\pm10^{-7}$, $h=\frac1{16}$ the recursion reproduces the exact Ising blocks to $10^{-10}$. All other operators enter with 
global blocks: scalars from $\Delta=0.02$ (from $\Delta=0.5$ in the computation of the smallest $c$), and spins $2$ to $24$ with twist 
at least $0.1$, on a grid of step $0.02$. Since the vacuum block has a pole at $c=\frac12$, this value itself is avoided: the computations 
at the Ising point use $c=\frac12\pm10^{-4}$, and $\eta_*$ is maximized over a grid in $c$ of step $0.005$ in $[0.46,0.56]$, supplemented 
by points between $10^{-4}$ and $10^{-3}$ from $\frac12$.

\paragraph{$d=2$, six points} The six-point problem is posed in the comb channel, with the vacuum Virasoro module written as a sum 
of global quasi-primaries and all operators up to chiral weight $8$. Crossing is expanded to second order in the three complex cross ratios around 
the regular hexagon, and comb-channel positivity is imposed by cutting planes in the intermediate operator $O_2$ (two rounds). 
The resulting conic programs are solved with Clarabel \cite{Clarabel}. The smallest allowed central charge $c_{\min}$ is located on a grid of step $0.0025$.
\section*{Declaration of generative AI and AI-assisted technologies in the manuscript preparation process}
During the preparation of this work the author used Claude Science (Anthropic) in order to carry out and document the numerical 
computations, write the code that plots the numerical data shown in the figures, and assist in drafting and editing the text. After using this tool, the author reviewed and edited the 
content as needed and takes full responsibility for the content of the publication.

\section*{Declaration of competing interest}
The author declares no known competing financial interests or personal relationships that could have appeared to influence the work reported in this paper.

\section*{Data availability}
The numerical data supporting the findings of this article (the outputs of the linear and semidefinite programs) and the scripts used 
to produce them are available from the author upon reasonable request.

\end{document}